\documentclass[aps,prl,reprint,superscriptaddress,floatfix]{revtex4-2}

\usepackage{amsmath,amssymb}
\usepackage{graphicx}
\usepackage{braket}
\usepackage{float}
\usepackage{placeins}
\usepackage{bm}
\usepackage{xcolor}

\begin{document}

\title{Exceptional Anomalous Landau Levels in Singular-Flat-Band Lattices}
\author{Mingda Hu}
\affiliation{National Laboratory of Solid State Microstructures, Jiangsu Physical Science
Research Center, School of Physics, Collaborative Innovation Center of Advanced
Microstructures, Nanjing University, Nanjing 210093, China}

\author{Xinyu Chen}
\affiliation{National Laboratory of Solid State Microstructures, Jiangsu Physical Science
Research Center, School of Physics, Collaborative Innovation Center of Advanced
Microstructures, Nanjing University, Nanjing 210093, China}

\author{Ruo-Yang Zhang}
\affiliation{National Laboratory of Solid State Microstructures, Jiangsu Physical Science
Research Center, School of Physics, Collaborative Innovation Center of Advanced
Microstructures, Nanjing University, Nanjing 210093, China}

\author{Wei Chen}
\affiliation{National Laboratory of Solid State Microstructures, Jiangsu Physical Science
Research Center, School of Physics, Collaborative Innovation Center of Advanced
Microstructures, Nanjing University, Nanjing 210093, China}

\author{Shining Zhu}
\affiliation{National Laboratory of Solid State Microstructures, Jiangsu Physical Science
Research Center, School of Physics, Collaborative Innovation Center of Advanced
Microstructures, Nanjing University, Nanjing 210093, China}

\author{Hui Liu}
\email{liuhui@nju.edu.cn}
\affiliation{National Laboratory of Solid State Microstructures, Jiangsu Physical Science
Research Center, School of Physics, Collaborative Innovation Center of Advanced
Microstructures, Nanjing University, Nanjing 210093, China}

\author{Qiang Wang}
\email{q.wang@nju.edu.cn}
\affiliation{National Laboratory of Solid State Microstructures, Jiangsu Physical Science
Research Center, School of Physics, Collaborative Innovation Center of Advanced
Microstructures, Nanjing University, Nanjing 210093, China}

\begin{abstract}
In conventional dispersive lattices, non-Hermitian nonreciprocal hopping merely dresses magnetic Landau levels (LLs) in field-independent skin envelopes without altering their spectral scaling or eigenstate completeness. Singular flat bands, however, host anomalous LLs (ALLs) governed purely by quantum geometry rather than semiclassical cyclotron motion, raising the question of how quantum geometry reshapes non-Hermitian Landau quantization. Here we demonstrate that nonreciprocal hopping in a singular-flat-band lattice fundamentally breaks both conventional invariances. Across general magnetic fluxes, nonreciprocity induces a state-dependent upward spectral shift near the flat band, while the magnetic field nonmonotonically tunes spatial localization, peaking along a universal weak-field critical line. Crucially, at rational flux, destructive sublattice interference and magnetic translation collapse the generalized Brillouin zone, merging the entire degenerate ALL manifold into a single macroscopic Jordan chain—realizing \emph{exceptional anomalous Landau levels} (EALLs). Our results highlight singular flat bands with nontrivial quantum geometry as a versatile platform for magnetically tunable high-order exceptional points and extreme wave-function manipulation.
\end{abstract}

\maketitle

\textit{Introduction.---}A perpendicular magnetic field quantizes closed cyclotron orbits of dispersive bands into Landau levels (LLs) via Onsager's semiclassical quantization~\cite{o1,o2,o3,q1}, underpinning quantum oscillations~\cite{o5} and the integer quantum Hall effect~\cite{hall1,hall2}, while magnetic translations organize their macroscopic guiding-center degeneracy~\cite{o4,ll1}. A dispersionless flat band lacks cyclotron orbits; however, at a singular band touching, its nontrivial quantum geometry mixes it with dispersive bands under a magnetic field. The resulting \emph{anomalous} LLs (ALLs) spread into the otherwise empty spectral region and accumulate toward the flat-band energy as $E_n\propto -1/n$~\cite{fb01,fb02,fb03,rhim2021singular_review}, forming a degenerate manifold rooted purely in quantum geometry.

In non-Hermitian systems, gain, loss, and nonreciprocal couplings reshape band topology and spectral symmetries~\cite{nh8,nh03,nh6,nh05,nh1,nh2,nh09}. A hallmark is the exceptional point (EP)~\cite{heiss2012physics,miri2019exceptional,nh09,li2023exceptional}, where $N$ eigenvalues and eigenvectors coalesce into an $N$-dimensional Jordan block, enabling unidirectional transport~\cite{lin2011unidirectional,feng2013experimental}, enhanced sensitivity~\cite{wiersig2014enhancing,chen2017exceptional,hodaei2017enhanced}, and chiral mode switching~\cite{doppler2016dynamically,zhang2019dynamically}. In extended lattices, nonreciprocity drives the non-Hermitian skin effect (NHSE), accumulating bulk states exponentially at open boundaries~\cite{hatano1996localization,nh01,nh04} as captured by generalized Brillouin zones (GBZs)~\cite{nh06,nh08,nh07,nh14}.

\begin{figure*}[htb]
\centering
\includegraphics[width=0.95\textwidth]{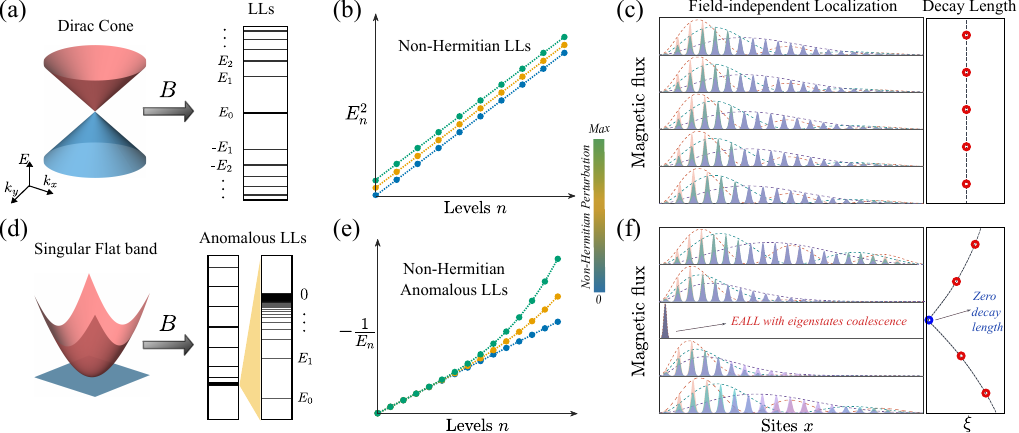}
\caption{Spectral and spatial responses of conventional and anomalous LLs to non-Hermitian nonreciprocity $\gamma$. (a),(b) Hermitian and non-Hermitian Dirac LLs, where $E_n^2\propto n$ persists up to an $n$-independent shift. (c) Right-eigenfunction profiles in the $n$th non-Hermitian Dirac LL; inset: field-independent localization length $\xi$. (d),(e) Singular flat band with Hermitian ALLs ($-1/E_n\propto n$) and non-Hermitian ALLs bent upward by $\Delta E_n\propto\gamma^2 n^2$ ($\propto\gamma^2 n^4$ in $-1/E_n$). (f) Right-eigenfunction profiles in the $n$th non-Hermitian ALL collapsing onto the boundary to form an EALL; inset: nonmonotonic, field-dependent $\xi$. In (c),(f), shaded colors denote distinct modes within one LL and dashed curves trace their envelopes.}
\label{fig:schematic}
\end{figure*}

Combining magnetic or synthetic gauge fields with non-Hermiticity yields rich phenomena~\cite{shen2018quantum,PhysRevLett.124.046401,nh012,schomerus2013parity,abbaszadeh2017sonic,gornik2021landau,wang2023continuum,zhang2024continuum}, and the interplay between LLs and the NHSE has attracted intense interest~\cite{m01,m02,m03,m04}, where magnetic confinement typically weakens skin accumulation~\cite{m01,m02,m03}. In conventional dispersive lattices—such as honeycomb (Dirac) and square lattices whose low-energy continuum models reduce to magnetic harmonic oscillators [Fig.~\ref{fig:schematic}(a)]—Peierls phases cancel out of directional hopping ratios, so nonreciprocity is absorbed into a flux-independent lattice similarity (imaginary gauge) transformation. This separability enforces two invariances: the continuum LL scaling ($E_n^2\propto n$ or $E_n\propto n$) persists up to an $n$-independent shift~\cite{PhysRevLett.124.046401,m01} [Fig.~\ref{fig:schematic}(b)], and the open-lattice NHSE localization length $\xi$ remains completely field-independent [Fig.~\ref{fig:schematic}(c)]~\cite{SM}.

Here we show that ALLs in a non-Hermitian nonreciprocal singular-flat-band lattice break both invariance properties at general magnetic flux. Spectrally, nonreciprocity $\gamma$ induces a state-dependent upward shift $\Delta E_n\propto\gamma^2 n^2$ near the flat band, bending $-1/E_n$ upward as $\gamma^2 n^4$ away from the Hermitian linear scaling. Spatially, the localization length $\xi$ is nonmonotonically tuned by the magnetic field across both rational and irrational fluxes, reaching maximal confinement along a universal weak-field line $\gamma\propto\alpha$ (magnetic flux) set by the flat-band quantum geometry. Crucially, at rational flux, magnetic translation and destructive sublattice interference collapse $\xi\to 0$ at critical nonreciprocity, merging the ALL manifold into a macroscopic high-order EP—an \emph{exceptional anomalous Landau level} (EALL) whose Jordan-chain order reaches the full Landau degeneracy. These findings demonstrate that quantum geometry can give rise to unconventional non-Hermitian magnetic phenomena and enable extreme control over energy spectra and wave-function localization via synthetic gauge fields.

\begin{figure*}[t]
\centering
\includegraphics[width=0.95\textwidth]{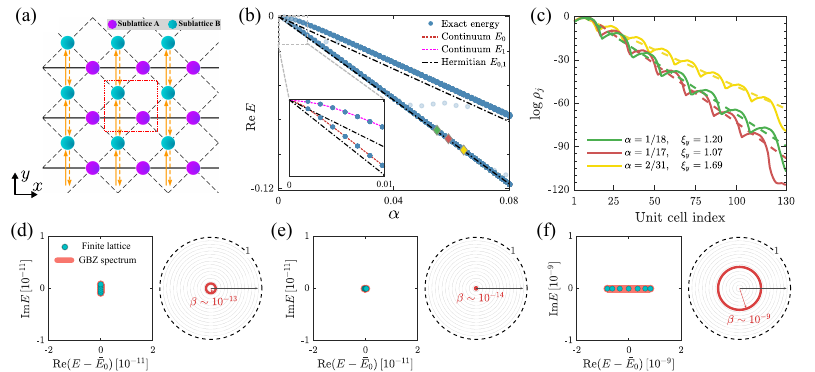}
\caption{Non-Hermitian ALLs and nonmonotonic magnetic-skin response in the checkerboard lattice. (a) Lattice geometry with reciprocal $A$--$A$ ($t_{AA}$, solid black) and $A$--$B$ ($t_{AB}$, dashed gray) hoppings, nonreciprocal $B$--$B$ hoppings $t_{BB}\pm\gamma$ (orange arrows), and unit cell (red dashed box). (b) Two lowest non-Hermitian ALLs versus flux $\alpha$: tight-binding spectra (blue circles), continuum theory (red/magenta dashed), and Hermitian ALLs ($\gamma=0$, black dashed); inset zooms into weak fields. (c) Summed right-eigenstate densities $\rho_j$ at $\alpha=1/18$ (green), $1/17$ (red), and $2/31$ (yellow) [diamonds in (b)], with exponential fits (dashed) giving $\xi_y=1.20$, $1.07$, and $1.69$. (d)--(f) Lowest-ALL finite-strip (cyan dots) and supercell-GBZ (red curves) spectra (left) and log-scale supercell GBZs (right) at the same three fluxes. Parameters: $t_{AA}=t_{BB}=t_{AB}=1$, $\gamma=0.0229$, $N_y=130$, $k_x=0$.}
\label{fig:model}
\end{figure*}

\textit{Lattice model and magnetic response.---}We consider the two-sublattice checkerboard lattice shown in Fig.~\ref{fig:model}(a), with unit lattice constant and unit reciprocal hopping amplitudes. Incorporating non-Hermitian nonreciprocal vertical hoppings $t_{BB}\pm\gamma=1\pm\gamma$ ($\gamma\in\mathbb R$) on the $B$ sublattice yields the zero-field Bloch Hamiltonian:
\begin{equation}
\begin{aligned}
	H(\mathbf k)=\chi \chi ^{\dagger }+\begin{pmatrix}
		0 & 0\\
		0 & 2i\gamma\sin k_y
	\end{pmatrix},\quad
\chi=\begin{pmatrix}
	1+e^{-ik_x}\\
	1+e^{-ik_y}
\end{pmatrix}.
\end{aligned}
\label{eq:bloch}
\end{equation}
In the Hermitian limit ($\gamma=0$), the zero-energy flat band $\varepsilon_-(\mathbf k)=0$ touches the dispersive band $\varepsilon_+(\mathbf k)=4+2\cos k_x+2\cos k_y$ quadratically at $\mathbf k=(\pi,\pi)$, where the singular, direction-dependent quantum distance of the flat-band eigenstates generates ALLs under a perpendicular magnetic field~\cite{rhim2019singular,fb01} [Fig.~\ref{fig:schematic}(d)]. Expanding Eq.~\eqref{eq:bloch} around $(\pi,\pi)$ at $\gamma=0$ under a magnetic flux $\alpha=\phi/\phi_0$ per unit cell (with inverse magnetic length squared $l_B^{-2}=b=2\pi\alpha$) couples Landau oscillator states $n$ and $n+2$ in the $\sigma_y$ eigenbasis $\ket{\pm}_y$. Each invariant sector $\{\ket{-,n}_y,\ket{+,n+2}_y\}$ ($n\ge 0$) produces a negative ALL branch~\cite{SM},
\begin{equation}
\begin{aligned}
E_n^-&=\frac{2n+3-2\sqrt{(n+1)(n+2)+1}}{2l_B^2}\\
&\simeq -\frac{3}{4l_B^2(2n+3)},
\end{aligned}
\label{eq:anomalousll}
\end{equation}
which accumulates algebraically toward the flat band at $E=0$ as $n\to\infty$.

\begin{figure*}[htb]
\centering
\includegraphics[width=1\textwidth]{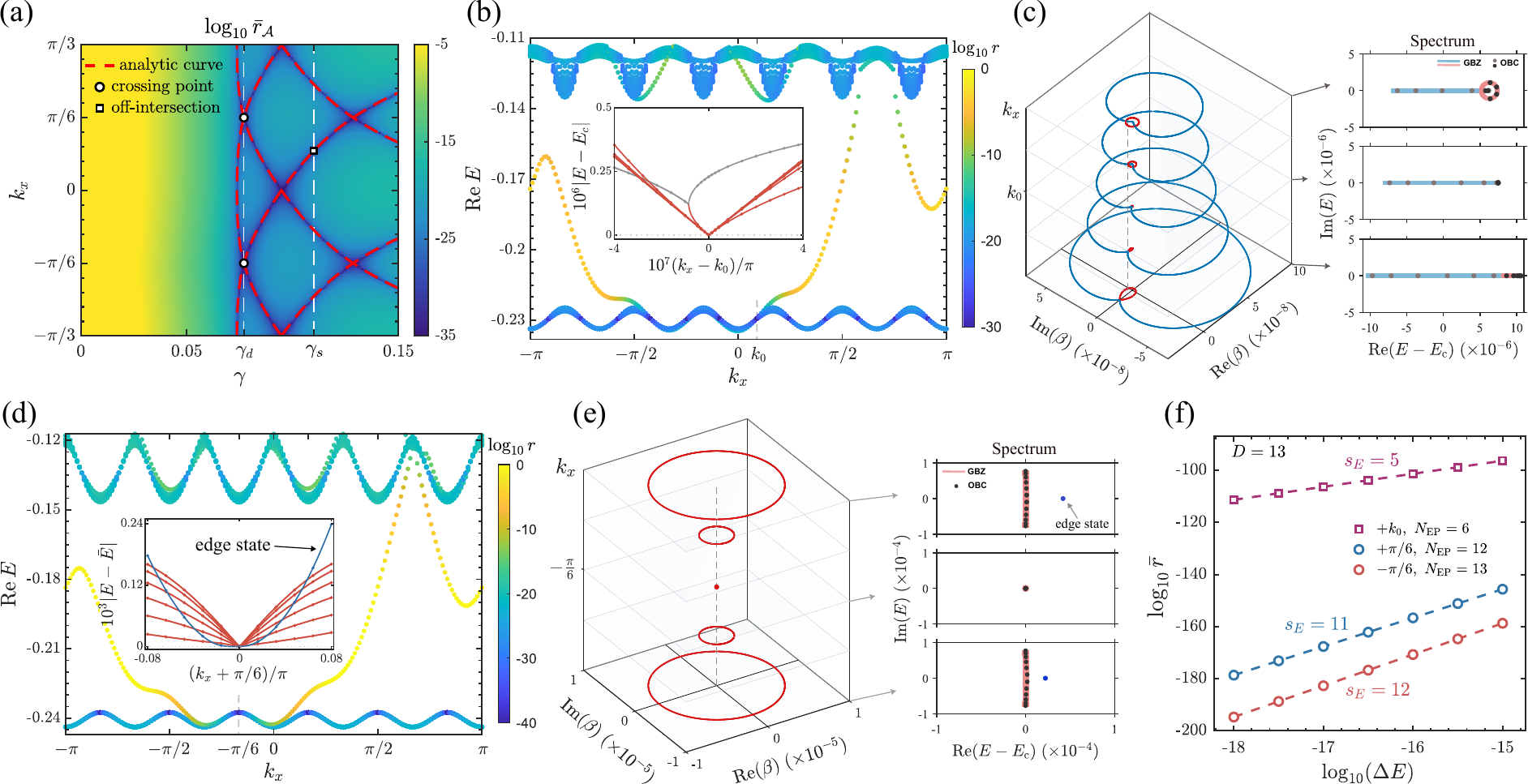}
\caption{EALLs on a finite strip at $\alpha=1/6$ ($N_y=78$, $D=13$). (a) Phase-rigidity map $\log_{10}\bar r_{\mathcal A}$ for the lowest ALL with analytic closing curves; circles mark adjacent double closings ($\gamma_d\simeq 0.0770$, $k_x=\pm\pi/6$) and the square marks a single closing ($\gamma_s=0.11$, $k_0\simeq 0.2848$). (b) Spectral flow versus $k_x$ at $\gamma_s$, colored by $\log_{10}r_n$; inset shows $|E-E_c|$ near $k_0$ where six real branches (red) form $N_{\rm EP}=6$. (c) Supercell GBZs at five $k_x$ near $k_0$ (left; one subband contracts to zero) and open-boundary (dots) versus GBZ (curves) spectra (right). (d),(e) Same as (b),(c) at $\gamma_d$ near $k_x=-\pi/6$: both GBZ branches collapse simultaneously, and bulk pairs (red) merge with the topological edge branch (blue) into $N_{\rm EP}=13$. (f) Log--log scaling of $\bar r_{\mathcal A}$ versus $\Delta E$ (averaged over $\pm\delta\gamma$); slopes $s_E=11,12,5$ (dashed) certify $N_{\rm EP}=12,13,6$.}
\label{fig:critical}
\end{figure*}

In contrast to conventional LLs whose level spacing is immune to nonreciprocity [Fig.~\ref{fig:schematic}(b)], turning on weak nonreciprocity $\gamma$ in our continuum model perturbs the  ALL spectrum into
\begin{equation}
E_n(\alpha,\gamma)=E_n^-+c_n\gamma^2.
\label{eq:anomalousll_shift}
\end{equation}
Here, $c_n\gamma^2$ arises from eliminating the nonreciprocal imaginary momentum drift via a Sturm--Liouville transformation, with $c_n\simeq 2(n+1)(n+2)$ \cite{SM}. Because $c_n\gamma^2\propto\gamma^2 n^2$ grows with $n$ while $|E_n^-|\propto\alpha/n$ shrinks toward the flat band, nonreciprocity bends $-1/E_n$ upward as $\Delta(-1/E_n)\simeq c_n\gamma^2/(E_n^-)^2\propto(\gamma/\alpha)^2 n^4$ [Fig.~\ref{fig:schematic}(e)].  The strip is periodic along $x$ and open along $y$, so we compute its tight-binding spectrum separately for each conserved momentum $k_x$. Figure~\ref{fig:model}(b) directly compares Eq.~\eqref{eq:anomalousll_shift} against exact tight-binding lattice spectra of the two lowest non-Hermitian ALLs ($n=0,1$) as a function of magnetic flux $\alpha$ at $\gamma=0.0229$. Relative to the Hermitian ALLs (black dashed curves), both branches shift upward toward the flat band, with a noticeably larger shift for $n=1$ than for $n=0$ reflecting the index-dependent prefactor $c_n$. As highlighted in the weak-field inset of Fig.~\ref{fig:model}(b), the analytical continuum theory (red and magenta dashed curves) quantitatively captures the exact lattice spectra (blue circles) at small $\alpha$, while the three marked diamonds identify the representative fluxes ($\alpha=1/18$, $1/17$, and $2/31$) examined below.

While Eq.~\eqref{eq:anomalousll_shift} governs the bulk level centers, the interplay of flux and nonreciprocity further drives a nonmonotonic spatial and spectral evolution within each ALL manifold [Figs.~\ref{fig:model}(c)--(f)]. Evaluating the normalized right-eigenstate cell density $\rho_j=\sum_{m\in\mathcal A}\bigl(|\psi_{A,j}^{(m)}|^2+|\psi_{B,j}^{(m)}|^2\bigr)$ summed over the lowest ALL manifold $\mathcal A$, and extracting the effective amplitude localization length $\xi_y$ from exponential fits to the decay tail [$\rho_j\sim e^{-2(j-j_{\rm peak})/\xi_y}$; Fig.~\ref{fig:model}(c)], we find maximal confinement at intermediate flux $\alpha=1/17$ ($\xi_y=1.07$), flanked by longer decay tails at both higher ($\alpha=2/31$, $\xi_y=1.69$) and lower ($\alpha=1/18$, $\xi_y=1.20$) fluxes. Concurrently, both the finite-strip spectral cluster and the magnetic-supercell GBZ [right panels of Figs.~\ref{fig:model}(d)--(f)] pinch sharply at $\alpha=1/17$ before re-expanding. Moreover, because the real-space strip Hamiltonian satisfies $\mathcal K H\mathcal K^{-1}=H$ ($\mathcal K$ denotes complex conjugation), decreasing $\alpha$ from $2/31$ and $1/17$ (purely real spectra) to $1/18$ induces a $\mathcal K$-symmetry-breaking transition into complex-conjugate pairs. This concerted spatial pinching, GBZ contraction, and real-to-complex transition heralds a nearby high-order EP. Such behavior is reminiscent of the GBZ collapse to the origin at infernal points, where an extensive number of eigenstates coalesce under open boundary conditions~\cite{RN155,Denner_2023,PhysRevB.110.L201104}.

\textit{EALLs at rational flux.---}To locate exact EALLs, we eliminate the $A$-sublattice amplitudes from $H\Psi=E\Psi$, reducing the strip to a nearest-neighbor 1D chain on the $B$ sublattice with energy-dependent backward and forward links $\ell_j(E)$ and $u_{j-1}(E)$ that combine direct $B$--$B$ hopping and $A$-mediated virtual processes~\cite{SM}. Destructive interference can close a backward link ($\ell_s=0$) while keeping its forward partner finite ($u_{s-1}=2\gamma\ne 0$). At rational flux $\alpha=p/q$, this unidirectional link repeats every magnetic period $T=q$. With period products $A_T(E)=\prod_{j=1}^T\ell_j(E)$ and $B_T(E)=\prod_{j=1}^T u_j(E)>0$, we parameterize the supercell Bloch factor on the GBZ as $\beta_T=\sqrt{A_T/B_T}\,e^{i\varphi}$ with $\varphi\in[0,2\pi)$. Non-Bloch transfer analysis then gives the GBZ radius and the open-boundary bulk dispersion~\cite{SM}

\begin{equation}
	\begin{gathered}
		\rho_T(E)=\sqrt{\left|\frac{A_T(E)}{B_T(E)}\right|},\\
		C_T(E)+(-1)^{T-1}2\sqrt{A_T(E)B_T(E)}\cos \varphi =0,
	\end{gathered}
	\label{eq:gbz_disp}
\end{equation}
where $C_T(E)$ is the spectral polynomial of the $T$-site open block cut at bond $s$. Unlike Dirac or square lattices with flux-independent $|A_T/B_T|^{1/T}$~\cite{SM}, here $A_T(E)$ depends strongly on flux $\alpha$, $k_x$, and $E$. Closing $\ell_s=0$ sets $A_T=0$ and collapses $\rho_T\to 0$; for this collapse to lie \emph{on the physical spectrum} and form a macroscopic EALL at $(E_c,\gamma_c,k_0)$, the cut block must simultaneously resonate: 
\begin{equation}
	\ell_s (E_c)=0\,[\rho_T(E_c)=0],\quad
	C_T(E_c)=0.
	\label{eq:criticalconditions}
\end{equation}
Squaring the dispersion in Eq.~\eqref{eq:gbz_disp}, $C_T(E)^2=4A_T(E)B_T(E)\cos^2 \varphi$, shows that near $E_c$—where $C_T(E)^2$ vanishes at least quadratically in $x\equiv E-E_c$—two closing regimes emerge:

\begin{itemize}
	\item \emph{Generic single closing:}
	For $\cos(Tk_x)\ne\pm 1$, only one backward link $\ell_s(E_c)=0$ closes per period, so $A_TB_T\propto x$ yields a simple root at $x=0$: one subband pins at $E_c$ ($\rho_T=0$) while its partner stays dispersive ($\rho_T\ge0$), coalescing only half the resonant states.
	\item \emph{Symmetry-selected adjacent double closing:}
	At $\cos(Tk_{x})=\pm 1$, two adjacent links $\ell_s(E_c)=\ell_{s+1}(E_c)=0$ close simultaneously, giving $A_TB_T\propto x^2$ and a double root at $x=0$: both subbands pin at $E_c$ with $\rho_T\to 0$, coalescing all resonant states into a full-order EALL.
\end{itemize}

In the weak-field limit $\alpha\to 0$, expanding the double-closing condition yields $\gamma_c\simeq -E_c/4$; substituting $E_0^-(\alpha)=-4g\alpha$ from Eq.~\eqref{eq:anomalousll} establishes a linear relation between the critical nonreciprocity $\gamma_c$ and the magnetic flux,
\begin{equation}
\gamma_c(\alpha)=g\alpha+O(\alpha^2),
\quad
g=\frac{\pi}{4}(2\sqrt3-3).
\label{eq:weakcritical}
\end{equation}

\textit{Numerical verification.}--We numerically demonstrate the emergence of EALLs at unit-numerator flux $\alpha=1/6$ ($T=6$) with $N_y=78$, hosting one LL state per period and thus $D=N_y/T=13$ states in total (general $p/q$ and higher ALLs are analyzed in Supplementary~\cite{SM}). To map level coalescence across $(k_x,\gamma)$ and quantify eigenvector nonorthogonality, we evaluate the biorthogonal phase rigidity~\cite{ep7} and its geometric mean over the coalescing lowest non-Hermitian ALL cluster $\mathcal A$,
\begin{equation}
r_n=\frac{|\langle L_n|R_n\rangle|}
{\sqrt{\langle L_n|L_n\rangle\langle R_n|R_n\rangle}},
\quad
\bar r_{\mathcal A}
=\left(\prod_{n\in\mathcal A}r_n\right)^{1/|\mathcal A|}.
\label{eq:rigidity}
\end{equation}
As shown in Fig.~\ref{fig:critical}(a), deep low-rigidity valleys with $k_x$-period $\pi/3$ trace the analytic simultaneous solutions of Eq.~\eqref{eq:criticalconditions}. Along a generic branch such as $\gamma_s=0.11$ and $k_0\simeq 0.2848$ [square in Fig.~\ref{fig:critical}(a)], a single backward link closes per period. At the symmetry momenta $k_{x}=\pm\pi/6$, adjacent links satisfy $\ell_{s}=\ell_{s+1}$, and the curve intersections pinpoint a pair of adjacent double closings at $\gamma_d\simeq 0.0770$  [circles in Fig.~\ref{fig:critical}(a)] where the EP order roughly doubles.

Figures~\ref{fig:critical}(b)--(f) contrast these two regimes on the open strip, where boundary truncation leaves $n=D-1=12$ complete interior resonant blocks plus terminal segments~\cite{SM}. At the single closing ($\gamma_s,k_0$), one GBZ contour shrinks to the origin as $k_x\to k_0$, while the other still extends to nonzero $|\beta_T|$ [Fig.~\ref{fig:critical}(c), left]. At $k_x=k_0$, six of the twelve interior resonant states coalesce at $E_c$, forming an order-6 EALL [Fig.~\ref{fig:critical}(b)]. At the double-closing nonreciprocity $\gamma_d$, both nearly overlapping GBZ branches collapse simultaneously as $k_x\to -\pi/6$ [Fig.~\ref{fig:critical}(e), left], coalescing all $12$ interior blocks; across both regimes, finite-strip eigenvalues match the analytical GBZ spectra [Figs.~\ref{fig:critical}(c),(e), right]. The final Jordan-chain order ($D-1$ versus $D$) is selected by a topological boundary branch sustained across the magnetic gap by the lowest band's biorthogonal Chern number $C_1=1$ [Fig.~\ref{fig:critical}(d)]~\cite{SM}. Because shifting $k_x$ translates the bulk guiding centers relative to the strip edges, this boundary mode remains detuned at $k_x=+\pi/6$—leaving the interior blocks in a Jordan chain $J_{D-1}$ ($N_{\rm EP}=12$)—whereas at $k_x=-\pi/6$ it becomes resonant ($E_e=E_c$) and couples to the bulk chain terminus, extending it to a full-degeneracy Jordan chain $J_D$ ($N_{\rm EP}=13$).

Finally, we verify the exceptional scaling of these macroscopic Jordan blocks by detuning $\delta\gamma=\gamma-\gamma_{d,s}$ at fixed $k_x$. Whenever all pairwise gaps within $\mathcal A$ open at the same perturbative order, the projector residue of an isolated $N_{\rm EP}$-state Jordan block dictates~\cite{ep7,ep5}
\begin{equation}
\bar r_{\mathcal A}\propto(\Delta E)^{N_{\rm EP}-1},\quad
\Delta E=\left[\frac1{N_{\rm EP}}\sum_{i\in\mathcal A}
|E_i-\bar E_{\mathcal A}|^2\right]^{1/2}.
\label{eq:linearscale}
\end{equation}
As demonstrated in Fig.~\ref{fig:critical}(f), the log--log slopes $s_E=N_{\rm EP}-1$ take the exact integer values $11$, $12$, and $5$, certifying $N_{\rm EP}=12,13$, and $6$. 


\begin{figure}[tbp]
\centering
\includegraphics[width=\columnwidth]{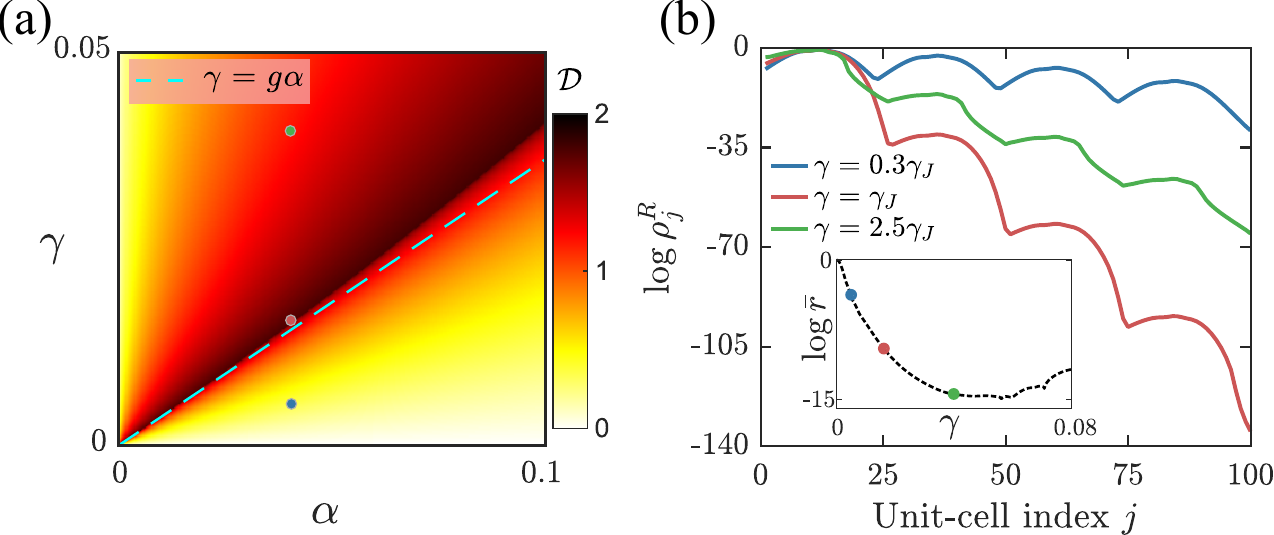}
\caption{Magnetic response at irrational flux. (a) Directionality rate $\mathcal D(E_0(\alpha),\alpha,\gamma)$ across $(\alpha,\gamma)$, with rational-EP asymptote $\gamma=g\alpha$ (cyan dashed) and sampled points $\gamma=(0.3,1,2.5)\gamma_J$ at $\alpha=(\sqrt2-1)/10$ (colored circles). (b) Representative lowest-ALL right-eigenstate densities $\rho_j$ ($N_y=100$, $k_x=0$) at those three $\gamma$ values, showing maximal confinement at $\gamma=\gamma_J$ (red). Inset: lowest-ALL mean phase rigidity $\log_{10}\bar r$ along the same cut.}
\label{fig:response}
\end{figure}

\textit{Magnetic response at irrational flux.---}At irrational flux $\alpha\notin\mathbb Q$, magnetic translation symmetry is lost, so Bloch bands and the supercell GBZ are no longer defined and no resonant block repeats periodically. Nevertheless, the strength of directional skin localization can still be quantified directly in real space from the asymmetry between forward and backward propagation. Specifically, for any flux and energy $z$ outside the spectrum, our $B$-sublattice recurrence yields the exact resolvent ratio $G_{B_i,B_j}(z)/G_{B_j,B_i}(z)=\prod_{m=i}^{j-1}[u_m(z)/\ell_{m+1}(z)]$ for $G(z)=(zI-H)^{-1}$ ($i<j$), which directly measures the skin-induced spatial bias without requiring translational periodicity~\cite{SM}. At irrational $\alpha$, the Peierls phase $\theta_m=k_x+2\pi\alpha m$ samples the unit circle ergodically, and Birkhoff's ergodic theorem reduces the asymptotic asymmetric propagation rate to the analytical phase average~\cite{SM}:
\begin{equation}
\begin{aligned}
\mathcal D(z,\alpha,\gamma)
&=\lim_{n\to\infty}\frac1n
\log\left|\frac{G_{B_i,B_{i+n}}(z)}{G_{B_{i+n},B_i}(z)}\right| \\
&=\frac1{2\pi}\int_0^{2\pi}
\log\left|\frac{u(\theta;z)}{\ell(\theta;z)}\right|d\theta.
\end{aligned}
\label{eq:directionrate}
\end{equation}
Evaluating Eq.~\eqref{eq:directionrate} via Jensen's formula at the leading lowest-ALL energy $E_0(\alpha)=-4g\alpha$ yields a universal weak-field scaling function $\mathcal D_0(\gamma/\alpha)$ with a sharp cusp maximum $\mathcal D_0^{\max}=2\log(1+\sqrt2)$ at $\gamma/\alpha=g$~\cite{SM}. Remarkably, the irrational-flux directionality maximum and the rational-flux double-closing EPs converge to the \emph{exact same} weak-field critical line $\gamma=g\alpha$ [Eq.~\eqref{eq:weakcritical}], governed by the singular-flat-band quantum geometry.

Figure~\ref{fig:response}(a) maps $\mathcal D(E_0(\alpha),\alpha,\gamma)$ across the $(\alpha,\gamma)$ plane: its finite-field ridge $\gamma_J=[2-2\cos(\pi\alpha/2)-E_0]/(4-E_0)$ merges tangentially with the rational-EP asymptote $\gamma=g\alpha$ as $\alpha\to 0$. Across the ridge at $\alpha=(\sqrt2-1)/10$ [colored circles in Fig.~\ref{fig:response}(a)], bulk right eigenstates achieve maximal confinement directly on the ridge ($\gamma=\gamma_J$, red) and relax on either side [blue and green in Fig.~\ref{fig:response}(b)]. Crucially, the inset of Fig.~\ref{fig:response}(b) reveals the key distinction from rational flux: although the geometric-mean phase rigidity $\bar r$ drops to $\sim 10^{-15}$, it remains strictly nonzero with its minimum displaced from $\gamma_J$~\cite{SM}. Lacking periodic block resonance, irrational flux preserves maximal directional localization and strong nonorthogonality without forming a macroscopic Jordan chain.

\textit{Conclusion.---}In summary, we have shown that singular-flat-band quantum geometry fundamentally breaks the flux-independent gauge separability of conventional non-Hermitian LLs, producing state-dependent spectral shifts and strongly flux-dependent skin localization. At rational flux, the entire degenerate ALL manifold coalesces into a macroscopic Jordan chain (EALL) at arbitrarily weak nonreciprocity ($\gamma_c\propto\alpha\ll 1$)—unlike trivial unidirectional chains requiring $\gamma=1$—while irrational flux preserves maximal directional confinement along the same quantum-geometric critical line. Our results highlight flat-band lattices with nontrivial quantum geometry as a versatile platform for magnetically tunable high-order EPs, directional amplification, and orbital-moment engineering~\cite{long2026geometry}, which can be readily realized in active photonic~\cite{liu2022complex}, acoustic~\cite{gu2022transient}, and topolectrical~\cite{exp_nonreciprocal_circuit} platforms.\\

\noindent  \textit{Acknowledgments.---}This work was supported by the National Key R$\&$D Program of China (No. 2023YFA1407600); the National Natural Science Foundation of China (No. 12474384); the Natural Science Foundation of Jiangsu Province (No. BK20233001); and the Fundamental Research Funds for the Central Universities, China; the National Natural Science Fund for Excellent Young Scientists Fund Program (Overseas) and the Fundamental and Interdisciplinary Disciplines Breakthrough Plan of the Ministry of Education of China (No. JYB2025XDXM106) \\

\noindent  \textit{Data availability.---}The data are available from the authors upon reasonable request.

\bibliographystyle{unsrt}
\bibliography{reference}

\end{document}